\documentclass[reprint, aps, prl, amsmath, amssymb, superscriptaddress]{revtex4-2}

\usepackage{graphicx} 
\usepackage{bm} 
\usepackage{bbm}
\usepackage{slashed}
\usepackage{euscript}
\usepackage{tikz}
\usetikzlibrary{patterns, patterns.meta, decorations.markings, decorations.pathmorphing, arrows, arrows.meta}
\usepackage{mathtools}
\usepackage{mathrsfs}
\usepackage[colorlinks=true, citecolor=blue!90!black, linkcolor=blue!90!black, linktocpage=true, urlcolor=red!70!black]{hyperref} 

\tikzset{midarrow/.style = {postaction = {decorate}, decoration = {markings, mark = at position #1 with {\arrow{Stealth[length = 2mm, width = 1.5mm]}}}}, midarrow/.default = 0.55}

\newcommand{\be}{\begin{equation}}
\newcommand{\ee}{\end{equation}}
\newcommand{\bea}{\begin{equation}\begin{aligned}}
\newcommand{\eea}{\end{aligned}\end{equation}}
\newcommand{\nn}{\nonumber}
\newcommand{\smsp}{\mkern1mu}

\newcommand{\llangle}{\langle\hspace{-0.25em}\langle}
\newcommand{\rrangle}{\rangle\hspace{-0.25em}\rangle}

\newcommand{\bC}{\mathbb{C}}

\newcommand{\bZ}{\mathbb{Z}}
\newcommand{\cH}{\mathcal{H}}
\newcommand{\cL}{\mathcal{L}}
\newcommand{\cM}{\mathcal{M}}

\newcommand{\cZ}{\mathcal{Z}}

\newcommand{\sA}{\mathsf{A}}
\newcommand{\sI}{\mathsf{I}}
\newcommand{\sR}{\mathsf{R}}
\newcommand{\sS}{\mathsf{S}}

\newcommand{\dd}{\mathrm{d}}

\newcommand{\U}{\mathrm{U}}

\newcommand{\ie}{\textit{i.e.}}

\usepackage[normalem]{ulem}

\DeclareMathOperator{\Tr}{Tr}

\DeclareMathOperator*{\ext}{ext}

\begin{document}

\title{Entanglement asymmetry from replica wormholes}

\author{Francesco Benini}
\email{fbenini@sissa.it}
\affiliation{SISSA, via Bonomea 265, 34136 Trieste, Italy}
\affiliation{INFN, Sezione di Trieste, via Valerio 2, 34127 Trieste, Italy}
 
\author{Ohad Mamroud}
\email{ohad.mamroud@epfl.ch}
\affiliation{SISSA, via Bonomea 265, 34136 Trieste, Italy}
\affiliation{INFN, Sezione di Trieste, via Valerio 2, 34127 Trieste, Italy}
\affiliation{Laboratory for Theoretical Fundamental Physics, Institute of Physics, \'Ecole Polytechnique F\'ed\'erale de Lausanne (EPFL), CH-1015 Lausanne, Switzerland}

\author{Neil Talwar}
\email{ntalwar@sissa.it}
\affiliation{SISSA, via Bonomea 265, 34136 Trieste, Italy}
\affiliation{INFN, Sezione di Trieste, via Valerio 2, 34127 Trieste, Italy}

\author{Michele Tortora}
\email{mitorto@sissa.it}
\affiliation{SISSA, via Bonomea 265, 34136 Trieste, Italy}
\affiliation{INFN, Sezione di Trieste, via Valerio 2, 34127 Trieste, Italy}

\author{Paul Veltman}
\email{pveltman@sissa.it}
\affiliation{SISSA, via Bonomea 265, 34136 Trieste, Italy}
\affiliation{INFN, Sezione di Trieste, via Valerio 2, 34127 Trieste, Italy}



\begin{abstract}

Exact global symmetries are widely believed to be forbidden in quantum gravity.
We investigate their nonperturbative violation within effective field theory by computing the entanglement asymmetry of Hawking radiation in two-dimensional Jackiw--Teitelboim gravity coupled to conformal matter and external reservoirs.
Although the perturbative theory possesses a global $\U(1)$ symmetry, replica wormholes produce nonvanishing radiation asymmetry after the Page time, demonstrating that the exact Hamiltonian cannot preserve the symmetry.
At late times, the asymmetry exhibits universal logarithmic growth, in agreement with predictions from Page's model.
Our computation leads to an island prescription for symmetry-averaged density matrices. The associated island is nested within the ordinary island, suggesting a geometric manifestation of the conditional expectation implementing symmetry averaging.

\end{abstract}


\maketitle

It is widely believed that exact global symmetries cannot exist in quantum gravity, and consequently that the corresponding charges cannot be exactly conserved \cite{Bekenstein:1971hc, *Banks:1988yz, *Giddings:1988cx, *Banks:2010zn}.
Although a general proof is not available, several arguments have been proposed, including \cite{Harlow:2018jwu, *Harlow:2018tng, Harlow:2020bee, Chen:2020ojn, Hsin:2020mfa}.
From a quantum-information perspective, quantum resource theory provides powerful tools for quantifying the degree to which quantum states, including mixed states, break a given symmetry \cite{Vaccaro:2007drw, Gour:2009hng, Casini:2019kex, Ares:2022koq} (see \cite{Chitambar:2018rnj, *Ares:2025onj} for reviews).
One such measure is \emph{entanglement asymmetry},
defined as the relative entropy between a density matrix and its symmetrisation.
It has been used to reveal phenomena such as a quantum Mpemba effect \cite{Ares:2022koq} and to study the detectability of symmetry breaking in random entangled states, including the Page model of black-hole radiation \cite{Ares:2023ggj, *Russotto:2024pqg}.

In this Letter, we use entanglement asymmetry to demonstrate how nonperturbative gravitational effects violate global symmetries in a tractable two-dimensional model of gravity coupled to matter. The perturbative description possesses a symmetry group $G$, but Euclidean replica wormholes obstruct the corresponding symmetry operators and lead to nonvanishing asymmetry. The underlying mechanism shares similarities with \cite{Chen:2020ojn}.

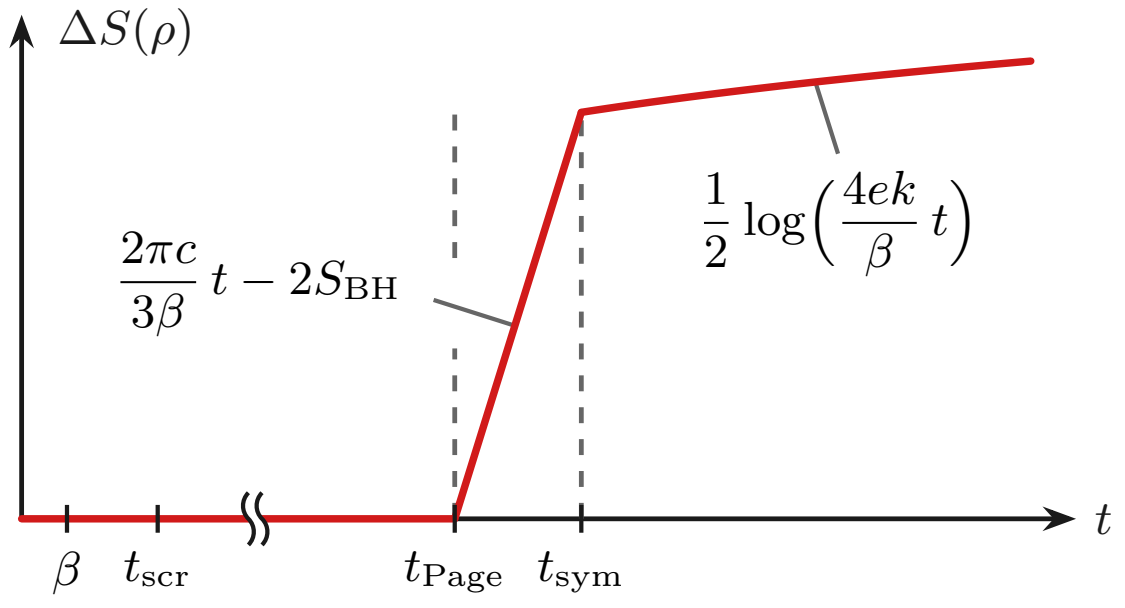
\begin{figure}
\centering
\begin{tikzpicture}[
x = .75cm, y = 1.15cm, font = \small,
axis/.style = {black!90, line width = .9pt,
-{Stealth[length = 2.2mm, width =1.6mm]}},
curve/.style = {red!80!black!90, line width = 1.4pt,
line cap = round, line join = round},
tick/.style = {black!90, line width = .8pt},
guide/.style = {black!60, line width = .9pt, dashed},
pointer/.style = {black!60, line width = .8pt},
annotation/.style = {black, inner sep = 3pt}]
\pgfmathsetmacro{\betaval}{10}
\pgfmathsetmacro{\cval}{10}
\pgfmathsetmacro{\SBHval}{4}
\pgfmathsetmacro{\kval}{20}
\pgfmathsetmacro{\tPageval}{3*\betaval*\SBHval/(pi*\cval)}
\pgfmathsetmacro{\tSymval}{4.93603}
\pgfmathdeclarefunction{linearbranch}{1}{%
\pgfmathparse{2*pi*\cval*#1/(3*\betaval)-2*\SBHval}%
}
\pgfmathdeclarefunction{logbranch}{1}{%
\pgfmathparse{0.5*ln(4*\kval*#1/\betaval)+0.5}%
}
\draw[axis] (0, 0) -- (9.3, 0) node[right] {$t$};
\draw[axis] (0, 0) -- (0, 2.9) node[right, shift={(0.15, -0.1)}] {$\Delta S(\rho)$};
\draw[guide] (\tPageval, 0) -- (\tPageval, 0.98);
\draw[guide] (\tPageval, 1.5) -- (\tPageval, {linearbranch(\tSymval)});
\draw[guide] (\tSymval, 0) -- (\tSymval, {linearbranch(\tSymval)});
\node[annotation, anchor=east] (linear) at (3.5, 1.35) {$\displaystyle \frac{2\pi c}{3\beta} \, t - 2 S_\text{BH}$};
\draw[pointer] ([xshift = 1mm, yshift = 3.5mm]linear.south east) -- (4.35, {linearbranch(4.35)});
\node[annotation, anchor=north] (logarithmic) at (7.2, 2.1) {$\displaystyle \frac{1}{2} \log \Bigl( \frac{4ek}\beta \, t \Bigr) $};
\draw[pointer] (logarithmic.north) -- (7.0, {logbranch(7.0)});
\draw[curve] (0, 0) -- (\tPageval, 0);
\draw[curve, domain = \tPageval:\tSymval, samples = 40, variable = \x] plot ({\x},{linearbranch(\x)});
\draw[curve, domain = \tSymval:8.9, samples = 100, variable = \x] plot ({\x},{logbranch(\x)});
\draw[tick] (\tPageval, .08) -- (\tPageval, -.08);
\draw[tick] (\tSymval, .08) -- (\tSymval, -.08);
\draw[tick] (0.4, .08) -- (0.4, -.08);
\draw[tick] (1.2, .08) -- (1.2, -.08);
\node[below, inner sep=2pt] at (\tPageval,-.12) {$t_\text{Page}$};
\node[below, inner sep=2pt] at (\tSymval,-.12) {$t_\text{sym}$};
\node[below, inner sep=2pt] at (0.4, -.12) {$\beta$};
\node[below, inner sep=2pt] at (1.2, -.12) {$t_\text{scr}$};
\fill[white] (1.97, 0.03) -- (2.03, -0.03) -- (2.15, -0.03) -- (2.09, 0.03) -- cycle;
\draw[tick] (2, 0.15) to[out=-135, in=135] (2, 0) to[out=-45, in=45] (2, -0.15);
\draw[tick] (2.12, 0.15) to[out=-135, in=135] (2.12, 0) to[out=-45, in=45] (2.12, -0.15);
\end{tikzpicture}
\caption{Schematic Page curve for asymmetry, obtained using the two replica-symmetric saddles. Gravitational corrections may smooth out the two transitions.}
\label{fig: curve}
\end{figure}

Specifically, we study the thermofield-double state \cite{Israel:1976ur, Maldacena:2001kr} describing a two-sided black hole, and compute the entanglement asymmetry of the emitted Hawking radiation in the semiclassical limit. We find that the asymmetry vanishes before the Page time \cite{Page:1993wv},
while it exhibits a universal logarithmic growth at late times (Fig.~\ref{fig: curve}).
Were the full Hamiltonian invariant under the global symmetry, the thermofield-double state would be symmetric and remain so under time evolution, and so would the reduced density matrix of the radiation
\footnote{Entanglement asymmetry is nonnegative, and monotonically nonincreasing under partial trace \cite{Vaccaro:2007drw, Benini:2025hbj}.}.
Therefore, the nonvanishing entanglement asymmetry that we find after the Page time implies that the global symmetry cannot be preserved by the nonperturbative Hamiltonian.

We compute the asymmetry using the gravitational replica formalism, setting up the saddle-point equations for an arbitrary number $n$ of replicas. In the $n\to 1$ limit, the equations lead to an extension of the quantum extremal surface prescription \cite{Engelhardt:2014gca} to symmetry-averaged quantum states. 
This yields an island formula for entanglement asymmetry, in which the ordinary and symmetry-averaged entropies are computed using independently extremised quantum extremal surfaces.

Technical details and further results will be presented in a forthcoming companion paper \cite{BMTTV-toappear}.

\medskip

\paragraph{The model.}
To obtain quantitative results, we work in two-dimensional (2d) Jackiw--Teitelboim (JT) dilaton gravity \cite{Teitelboim:1983ux, *Jackiw:1984je} coupled to conformal matter. This system, which models a two-sided black hole in AdS$_2$, is further coupled to external reservoirs \cite{Almheiri:2019psf}, cleanly separating the black hole from its Hawking radiation.

The action for the system, written in Euclidean signature, consists of three terms:
\be
\label{action}
I = - \chi S_0 + I_\text{JT}[g, \Phi] - \log Z_\text{mat}[g] \,.
\ee
The first term is the Einstein--Hilbert action, which in 2d reduces to the topologically invariant Euler characteristic $\chi$ and weights different topologies by $e^{\chi S_0}$.
The second term is the action of JT gravity with negative cosmological constant:
\be
I_\text{JT} = - \!\int_\cM \!\!\! \dd^2x \, \sqrt{g} \, \frac{\Phi}{4\pi} \, (R + 2) \, - \!\int_{\partial \cM} \!\!\!\!\! \dd\tau \sqrt{\gamma} \, \frac{\Phi}{2\pi} \, (K - 1)
\ee
where $g$ is the bulk metric on $\cM$ with Ricci scalar $R$, $\gamma$ is the induced metric on the boundary $\partial \cM$, and $K$ is the extrinsic curvature. The scalar field $\Phi$ is known as the dilaton. Since it appears linearly, its path integral sets $R = -2$, so the geometry is locally isometric to hyperbolic space. A factor of $\frac{1}{4G_\text{N}}$ has been absorbed into the dilaton, and units are such that the AdS length scale is set to 1. JT gravity is supplemented with boundary conditions \cite{Almheiri:2014cka, Maldacena:2016upp}
\be
\label{dir bc}
\gamma_{\tau\tau} \big|_{\partial \cM} = 1/\epsilon^2 \,, \qquad\qquad \Phi \big|_{\partial \cM} = \phi_r / \epsilon \,,
\ee
where the parameters $\epsilon$ and $\phi_r$ have units of length, and $\epsilon$ is taken to zero.
The third term is the quantum effective action of matter, which we take to be a 2d conformal field theory (CFT) with central charge $c$.
We consider a matter theory with a global $\U(1)$ symmetry (non-Abelian or discrete symmetries can be studied as well \cite{BMTTV-toappear}).

The theory is coupled to an external reservoir---\ie, a nongravitating quantum field theory---at its asymptotic boundary \cite{Almheiri:2019yqk}. Concretely, the reservoir is an identical copy of the matter CFT living on flat space. The metric and dilaton still satisfy the boundary conditions \eqref{dir bc}, whereas on matter fields we impose transparent boundary conditions.  This allows energy to leak across the two parts of the system.

We study the thermofield-double (TFD) state of the coupled system at inverse temperature $\beta$, and work in the semiclassical limit where both $S_0$ and $\phi_r/\beta$ are large. The first condition suppresses contributions from higher-genus topologies, while the second suppresses fluctuations of the Schwarzian mode $\varphi$ arising after integrating out the dilaton. We also take the matter central charge $c$ to be large, so that quantum corrections from $\varphi$ are subdominant. Later, we will further restrict to $\phi_r/\beta \gg c$, so that the Bekenstein--Hawking (BH) entropy above extremality is much larger than the entropy of matter fields outside the horizon.

\begin{figure}[t]
\centering
\begin{tikzpicture}[scale = 0.40, baseline = 0]
\fill[blue!8] (2, 4.2) -- (2, -4.2) -- (-2, -4.2) -- (-2, 4.2) -- cycle;
\draw (-4, 0) -- (0, 4) -- (4, 0) -- (0, -4) -- cycle;
\draw (-2, -2) -- (2, 2);
\draw (-2, 2) -- (2, -2);
\draw[dashed, line width=0.8, purple!80] (-4,0) -- (4,0);
\draw[line width = 0.8] (-2, -4.2) -- (-2, 4.2);
\draw[line width = 0.8] (2, -4.2) -- (2, 4.2);
\draw[Stealth-Stealth, line width = 0.7] (-1.3, 1.3) node[shift={(0.27, 0.22)}] {\small$w^-$} -- (0,0) -- (1.3, 1.3) node[shift={(-0.13, 0.22)}] {\small$w^+$};
\draw[Stealth-Stealth, line width = 0.7] (1.3, 0.7) node[shift={(0.07, -0.48)}] {\small$y^-$} -- (2,0) -- (2.7, 0.7) node[shift={(0.02, -0.48)}] {\small$y^+$};
\end{tikzpicture}
\hspace{2em}
\begin{tikzpicture}[scale = 0.6, baseline = 0]
\draw (-2.8, -2) -- (2.8, -2) -- (2.8, 2) -- (-2.8, 2) -- cycle;
\draw[fill, blue!8] (0, 0) circle (1.1);
\draw[dashed, line width = 0.8, purple!80] (-2.8, 0) -- (2.8, 0);
\draw[line width = 0.8] (0, 0) circle (1.1);
\node[anchor = north east] at (2.85, 1.95) {$w$};
\draw[line width = 0.6] (2.1, 1.85) -- (2.1, 1.35) -- (2.65, 1.35);
\end{tikzpicture}
\caption{Left: The lightcone coordinates $w^\pm$ cover a patch of the two-sided AdS$_2$ black hole (shaded) glued to the reservoirs (white), while $y^\pm$ cover the right wedge outside the horizon.
Right: Euclidean geometry, given by a hyperbolic disk (shaded) extended by flat space. The dashed line corresponds to $t=0$ on either side, \ie\ to $\tau = 0$ mod $\beta/2$.}
\label{fig: AdS solution}
\end{figure}
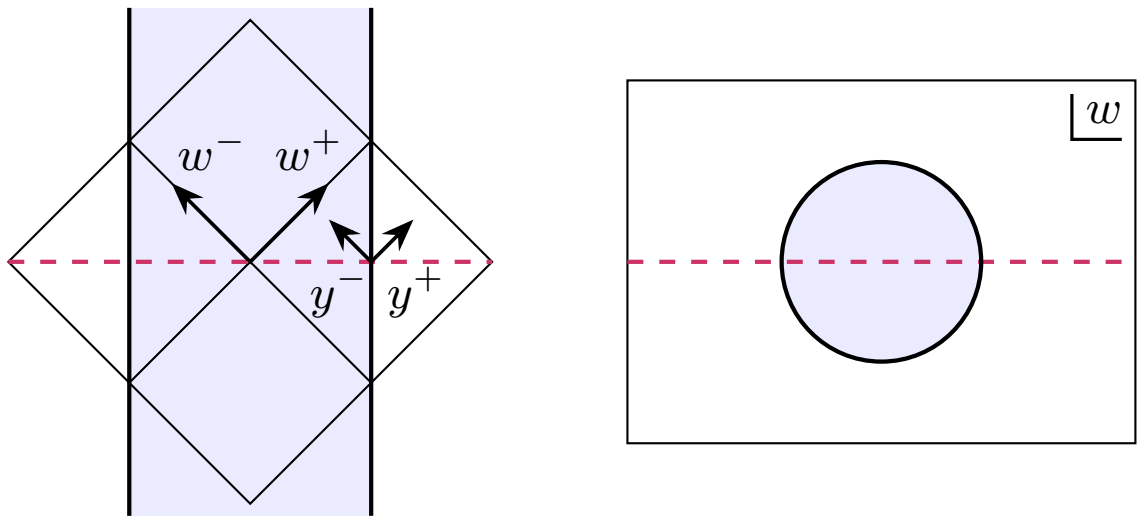

Semiclassically, the TFD state is described by AdS$_2$ with matter in the Hartle--Hawking state \cite{Hartle:1976tp, Maldacena:2001kr}. In lightcone coordinates $w^\pm$, the gravitational solution on the patch depicted in Fig.~\ref{fig: AdS solution}-left is
\be
\label{Lorentzian solution}
\dd s^2 = - \frac{4 \, \dd w^+ \dd w^-}{(1 + w^+w^-)^2} \,,\quad \Phi = \frac{2 \pi \phi_r}{\beta} \, \frac{1 - w^+ w^-}{1 + w^+ w^-} \,,
\ee
in the region $w^+ w^- > - 1 + \frac{4\pi\epsilon}{\beta}$. The horizons are at \raisebox{0pt}[0pt][0pt]{$w^+ w^- = 0$}, while the two conformal boundaries are at $w^+ w^- = -1$. In the right exterior wedge, where $w^+>0$ and $w^-<0$, we introduce a pair of lightcone coordinates $y^\pm = t \pm x$ by $w^\pm = \pm e^{\pm 2\pi y^\pm / \beta}$. The right conformal boundary is the surface $x=0$ parametrised by the time coordinate $t$. The region $x>0$ is the right exterior reservoir, which is a copy of half of Minkowski space with metric $\dd s^2 = - \dd y^+ \dd y^- / \epsilon^2$. Note that the gluing is performed at small but finite $\epsilon$, with the limit $\epsilon \to 0$ taken at the end, but we have suppressed corrections in $\epsilon$. There is a similar description of the left reservoir.

In Euclidean time $\tau = i t$ one introduces a complex coordinate $w$ and analytically continues $w^+ = \bar w$, $w^- = - w$. The metric in \eqref{Lorentzian solution} becomes the hyperbolic metric on the disk $|w| < 1 - \frac{2\pi \epsilon}{\beta}$ (Fig.~\ref{fig: AdS solution}-right). The region outside the circle is the reservoir, parametrised by a complex coordinate $y = x + i \tau$ related to $w = e^{2\pi y/\beta}$. The interface between the two regions is the unit circle $w = e^{2 \pi i \tau/\beta}$ parametrised by Euclidean time $\tau \sim \tau + \beta$.

\medskip

\paragraph{The observable.}
The asymmetry of a quantum state $\rho$ with respect to a symmetry group $G$ can be quantified by comparing $\rho$ with its symmetrisation $\rho_\sS$. For a $\U(1)$ symmetry
\footnote{In the non-Abelian case one integrates with respect to the Haar measure, and for discrete groups one sums over the elements. The formula generalises to higher and noninvertible symmetries as well \cite{Benini:2025lav}.}:
\be
\rho_\sS = \int_0^{2\pi} \frac{\dd\theta}{2\pi} \, U_\theta \, \rho \, U_\theta^{-1} \,,
\ee
where $U_\theta$ is the unitary operator implementing a $\U(1)$ transformation by angle $\theta$ on the Hilbert space. Entanglement asymmetry $\Delta S$ \cite{Ares:2022koq} is defined as the relative entropy between $\rho$ and $\rho_\sS$, and can be written as a difference of von Neumann entropies:
\be
\Delta S(\rho) = S(\rho \Vert \rho_\sS)  = S(\rho_\sS) - S(\rho)
\ee
where $S(\rho) \equiv - \Tr (\rho \log \rho)$.  It is often convenient to first compute the R\'enyi asymmetries,
\be
\Delta S_n(\rho) = \frac1{1-n} \log \Bigl( \Tr\bigl( \rho_\sS^n\bigr) / \Tr\bigl( \rho^n \bigr) \Bigr) \,,
\ee
and then take the limit $\Delta S = \lim_{n\to 1} \Delta S_n$. In turn,
\be
\label{integrated charged moment}
\Tr\bigl( \rho_\sS^n \bigr) = \int\! \dd\vec\theta \; \Tr \bigl( \rho \, U_{\theta_1} \, \rho \, U_{\theta_2} \ldots \rho \, U_{\theta_n} \bigr)
\ee
where $\dd \vec\theta = \dd\theta_1 \ldots \dd\theta_{n-1} / (2\pi)^{n-1}$ and the total angle vanishes, \ie, $\theta_n \equiv - (\theta_1 + \ldots + \theta_{n-1})$ mod $2\pi$.

When $\rho$ is a reduced density matrix on a subregion $\sA$ with a path-integral realisation on a (Euclidean) manifold $M$ with a spatial cut along $\sA$, the integrand in \eqref{integrated charged moment}, called a charged moment, can be expressed as a ratio of twisted partition functions on replicated geometries $M_n$ \cite{Callan:1994py, *Holzhey:1994we, Ares:2022koq}:
\be
\label{charged moments as part funcs}
\Tr \bigl( \rho \, U_{\theta_1} \ldots \rho \, U_{\theta_n} \bigr) = \cZ_\theta[M_n] / \cZ[M_1]^n \,.
\ee
Here $M_n$ is obtained by cyclically gluing $n$ copies of $M$ along the cut, and $\cZ_\theta$ is a Euclidean partition function twisted by inserting the operators $U_{\theta_j}$ along the cuts from the $j$-th copy to the next. The operators $U_{\theta_j}$ are codimension-one topological symmetry defects \cite{Gaiotto:2014kfa} extending along the cuts
\footnote{Subtleties related to the cut endpoints in the presence of 't~Hooft anomalies are discussed in \cite{BTV-toappear}.}.

In turn, partition functions on replicated geometries can be viewed as correlation functions of twist operators in a replicated theory on the original geometry \cite{Calabrese:2004eu}. In 2d, the twist operators $\sigma_n$, $\bar\sigma_n$ are scalar primaries at the endpoints of a $\bZ_n$ topological line $\cL_n$ that runs along the intervals in $\sA$ and cyclically permutes the $n$ copies of the theory. The additional twists by angles $\theta_j$ are incorporated by dressed twist operators $\sigma_n^\theta$, $\bar\sigma_n^\theta$ attached to $\bZ_n \ltimes U(1)^n$ lines $\cL_{n,\theta}$. As long as the angles $\theta_j$ sum up to 0 mod $2\pi$, their conformal dimensions
\be
\Delta_n^\theta \equiv \Delta_n = \Bigl( n - \frac1n \Bigr) \, \frac{c}{12}
\ee
do not depend on the angles \cite{Capizzi:2023yka, *Benini:2024xjv}.

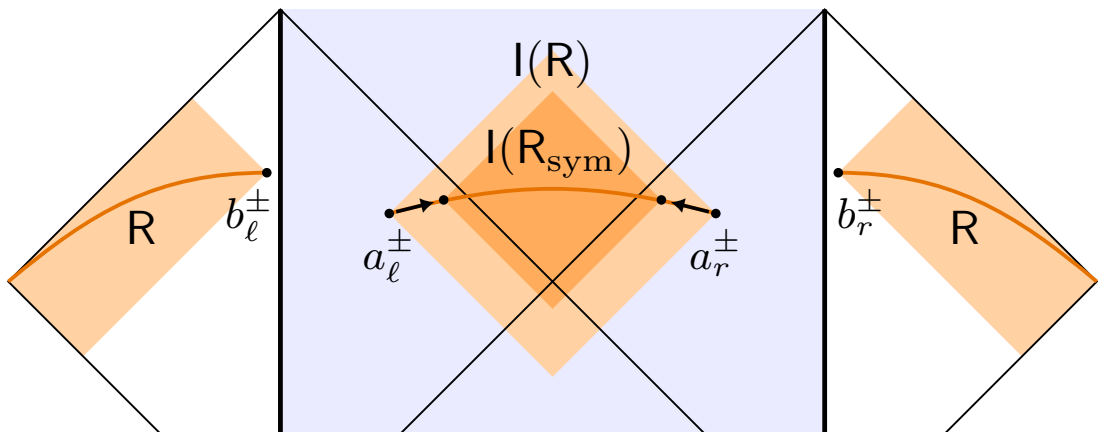
\begin{figure}[t]
\centering
\scalebox{0.9}{\begin{tikzpicture}
\clip (-4.02, 2.02) rectangle (4.02, -1.1);
\fill[blue!8] (2, 2.0) -- (2, -2.0) -- (-2, -2.0) -- (-2, 2.0) -- cycle;
\fill[orange!36] (-4, 0) -- (-2.65, 1.35) -- (-2.1, 0.8) -- (-3.45, -0.55) -- cycle;
\fill[orange!36] (4, 0) -- (2.65, 1.35) -- (2.1, 0.8) -- (3.45, -0.55) -- cycle;
\fill[orange!36] (-1.2, 0.5) -- (0, 1.7) -- (1.2, 0.5) -- (0, -0.7) -- cycle;
\fill[orange!64] (-0.8, 0.6) -- (0, 1.4) -- (0.8, 0.6) -- (0, -0.2) -- cycle;
\draw (2, 2) -- (4, 0) -- (2, -2) -- (-2, 2) -- (-4, 0) -- (-2, -2) -- cycle;
\draw[line width=1] (2, 2) -- (2, -2);
\draw[line width=1] (-2, 2) -- (-2, -2);
\draw[orange!90!black, line width=.8] (-4, 0) to[out=40, in=180] (-2.1, 0.8);
\draw[orange!90!black, line width=.8] (4, 0) to[out=140, in=0] (2.1, 0.8);
\fill (-2.1, 0.8) circle (1pt);
\fill (2.1, 0.8) circle (1pt);
\node at (-3.025, 0.40) {\normalsize $\sR$};
\node at (3.025, 0.40) {\normalsize $\sR$};
\node[below=2pt] at (-2.225, 0.85) {$b_\ell^\pm$};
\node[below=2pt] at (2.27, 0.85) {$b_r^\pm$};
\draw[orange!90!black, line width=.8] (-1.2, 0.5) to[out=15, in=165] (1.2, 0.5);
\fill (-1.2, 0.5) circle (1pt);
\node[below=2pt] at (-1.2, 0.55) {$a_\ell^\pm$};
\fill (1.2, 0.5) circle (1pt);
\node[below=2pt] at (1.2, 0.55) {$a_r^\pm$};
\node at (0, 1.60) {\normalsize $\sI(\sR)$};
\fill (-0.8, 0.6) circle (1pt);
\fill (0.8, 0.6) circle (1pt);
\node at (0.05, 0.95) {\normalsize $\sI(\sR_\text{sym})$};
\draw[black,-{Latex[length=1mm,width=1.15mm]}, line width=0.75pt, shorten <=1.5pt, shorten >=2pt]
(-1.2, 0.5) -- (-0.8, 0.6);
\draw[black,-{Latex[length=1mm,width=1.15mm]}, line width=0.75pt, shorten <=1.5pt, shorten >=2pt] (1.2, 0.5) -- (0.8, 0.6);
\end{tikzpicture}}
\caption{The island $\sI(\sR_\text{sym})$ for $\rho_\sS$ is nested inside the island $\sI(\sR)$ for $\rho$. The orange diamonds denote the domains of causal dependence of the corresponding regions.}
\label{fig: regions}
\end{figure}

Our goal is to compute the entanglement asymmetry $\Delta S\bigl( \rho(t) \bigr)$ of the radiation emitted by the black hole and collected by the reservoirs, as a function of time, under forward evolution on both sides of the TFD state. To this end, as in \cite{Almheiri:2019yqk}, we consider the reduced density matrix $\rho$ on a two-sided region $\sR$ that covers the reservoirs (Fig.~\ref{fig: regions}). We perform the computation in Euclidean space, and then analytically continue to Lorentzian time.

\begin{figure}[t]
\centering
\scalebox{0.80}{\begin{tikzpicture}
\begin{scope}
\draw[line width=0.6] (-2, -1.5) -- (-2, 1.5) -- (2, 1.5) -- (2, -1.5) -- cycle;
\draw[line width=0.8, pattern={Lines[angle=135, distance=4pt, line width=0.2pt]}] (0,0) circle (0.7);
\fill (-1,0) circle (1.4pt);
\fill (1,0) circle (1.4pt);
\draw[blue!65, line width=1, midarrow=0.7] (1, 0) .. controls (1.12, 0.20) and (1.65, 0.20) .. node[pos=0.6, above=2pt, text=black] {\large $U_{\theta_1}$} (2, 0.20);
\draw[blue!65, line width=1, midarrow=0.6] (-2, 0.20) .. controls (-1.65, 0.20) and (-1.12, 0.20) .. (-1, 0);
\draw[decoration={zigzag, segment length=1.4mm, amplitude=0.3mm}, decorate, line width=0.8] (-1, 0) -- (-2, 0);
\draw[decoration={zigzag, segment length=1.4mm, amplitude=0.3mm}, decorate, line width=0.8] (1, 0) -- (2, 0);
\end{scope}
\begin{scope}[xshift=6cm]
\node at (-2.95, -0.02) {\LARGE $\cdots$};
\draw[line width=0.6] (-2, -1.5) -- (-2, 1.5) -- (2, 1.5) -- (2, -1.5) -- cycle;
\draw[line width=0.8, pattern={Lines[angle=135, distance=4pt, line width=0.2pt]}] (0, 0) circle (0.7);
\fill (-1,0) circle (1.4pt);
\fill (1,0) circle (1.4pt);
\draw[blue!65, line width=1, midarrow=0.7] (1,0) .. controls (1.12, 0.20) and (1.65, 0.20) .. node[pos=0.6, above=2pt, text=black] {\large $U_{\theta_n}$} (2, 0.20);
\draw[blue!65, line width=1, midarrow=0.6] (-2, 0.20) .. controls (-1.65, 0.20) and (-1.12, 0.20) .. (-1, 0);
\draw[decoration={zigzag, segment length=1.4mm, amplitude=0.3mm}, decorate, line width=0.8] (-1, 0) -- (-2, 0);
\draw[decoration={zigzag, segment length=1.4mm, amplitude=0.3mm}, decorate, line width=0.8] (1, 0) -- (2, 0);
\end{scope}
\end{tikzpicture}}
\caption{Euclidean configurations in the reservoirs, used as boundary conditions for computing $\Tr \bigl( \rho \, U_{\theta_1} \ldots \rho \, U_{\theta_n} \bigr)$. The hatched areas are empty. One possible filling is with $n$ disks.}
\label{fig: boundary conditions}
\end{figure}
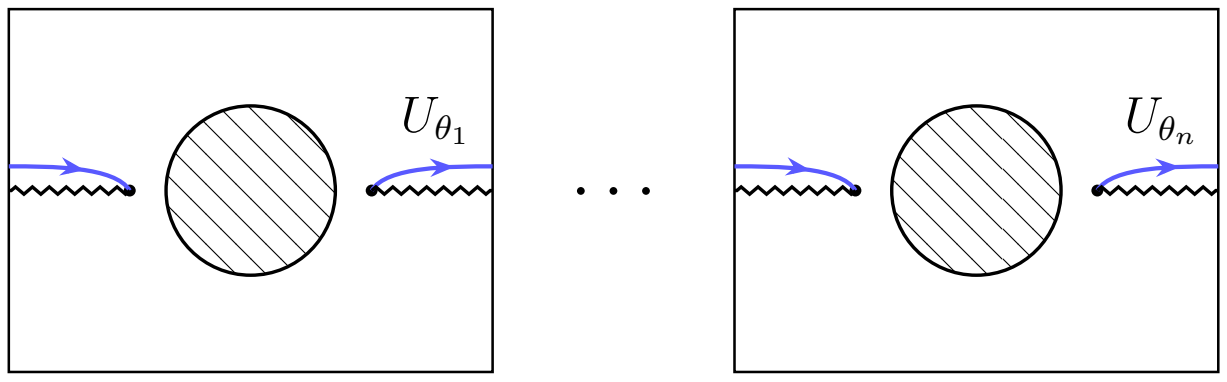

\medskip

\paragraph{The computation.} We start evaluating $\Tr(\rho_\sS^n)$, whose charged moments are path integrals on replicated manifolds $M_n$ decorated by topological lines running between the branch points (normalised by $\cZ[M_1]^n$). In the reservoirs, the Euclidean configurations are the ones of Fig.~\ref{fig: boundary conditions}. They play the role of boundary conditions for the central hatched regions where gravity is dynamical and one should evaluate the gravitational path integral. In the semiclassical expansion, one sums over geometries of different topologies that fill in the boundary conditions and solve the equations of motion (EOMs). We focus on two $\bZ_n$-replica-symmetric solutions that are expected to dominate in different regimes
\footnote{These two topologies are believed to dominate the Page curve computation \cite{Almheiri:2019qdq, Penington:2019kki} away from the transition, and correspond to the leading contributions in the Page model \cite{Ares:2023ggj, *Russotto:2024pqg, BMTTV-toappear}.}.

One filling consists of $n$ disconnected disks, contributing to \eqref{charged moments as part funcs} with topological weight 1. Notice that $\cZ[M_1]$ is always dominated by the disk filling (higher-genus fillings are suppressed by $e^{(\chi-1) S_0}$). On the resulting topology, the topological lines can be continuously deformed through the disks and the point at infinity until they annihilate against each other. Thus, the disk contributions to the traces are independent of the rotation angles, $\Tr ( \rho \, U_{\theta_1} \ldots \rho \, U_{\theta_n} ) |_\text{disk} = \Tr (\rho^n) |_\text{disk}$, and consequently
\be \label{eq:disk moments}
\Tr(\rho_\sS^n) \big|_\text{disk} = \Tr(\rho^n) \big|_\text{disk} \,.
\ee

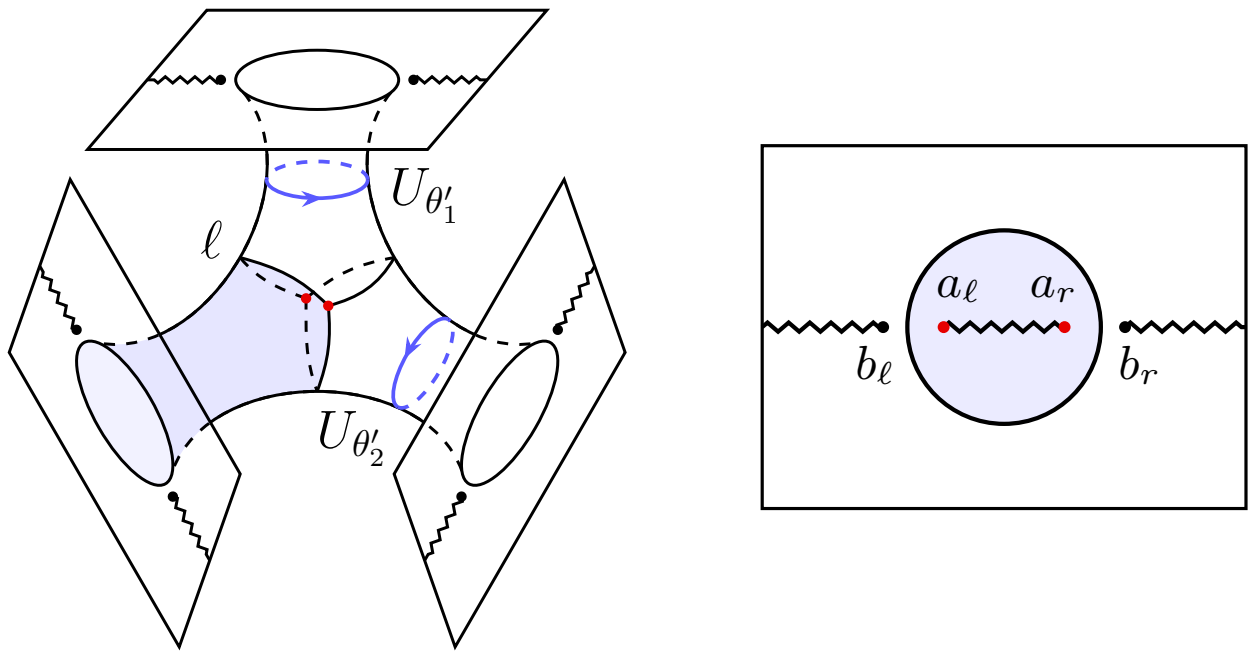
\begin{figure}[t]
\raisebox{-1.0em}{\scalebox{0.70}{\begin{tikzpicture}[scale=.7]
\def\r{1.1} 
\def\s{0.4} 
\def\b{70} 
\def\a{25} 
\coordinate (1l) at ({-\r*cos(\a)},{3-\s*sin(\a)});
\coordinate (1r) at ({ \r*cos(\a)},{3-\s*sin(\a)});
\begin{scope}[rotate=-120]
\coordinate (2t) at ({-\r*cos(\a)},{3-\s*sin(\a)});
\coordinate (2b) at ({ \r*cos(\a)},{3-\s*sin(\a)});
\end{scope}
\begin{scope}[rotate=120]
\coordinate (3b) at ({-\r*cos(\a)},{3-\s*sin(\a)});
\coordinate (3t) at ({ \r*cos(\a)},{3-\s*sin(\a)});
\end{scope}
\coordinate (q1) at (0.15, -0.05);
\coordinate (q2) at (-0.15, 0.05);
\path (-1.49,3.94) coordinate (pA) (3.1,3.94) coordinate (pB) (1.49,2.06) coordinate (pC) (-3.1,2.06) coordinate (pD);
\path[rotate=-120] (-1.49,3.94) coordinate (qA) (3.1,3.94) coordinate (qB) (1.49,2.06) coordinate (qC) (-3.1,2.06) coordinate (qD);
\path[rotate=120, xscale=-1] (-1.49,3.94) coordinate (rA) (3.1,3.94) coordinate (rB) (1.49,2.06) coordinate (rC) (-3.1,2.06) coordinate (rD);
\path (1r) to[bend left=-{\b}] coordinate[pos=.5] (m12) (2t);
\path (2b) to[bend left=-{\b}] coordinate[pos=.5] (m23) (3b);
\path (1l) to[bend left={\b}] coordinate[pos=.5] (m31) (3t);
\fill[blue!10] (3b) -- (m23) to[out=70,in=275] (q1) to[out=135,in=345] (m31) -- (3t) -- cycle;
\fill[white] (1l) to[bend left={\b}] (3t) -- cycle;
\fill[white] (2b) to[bend left=-{\b}] (3b) -- cycle;
\draw[line width=0.8] (pA) -- (pB) -- (pC) -- (pD) -- cycle;
\draw[line width=0.8] (qA) -- (qB) -- (qC) -- (qD) -- cycle;
\draw[line width=0.8] (rA) -- (rB) -- (rC) -- (rD) -- cycle;
\draw[line width=0.8, dashed] (1r) to[bend left=-{\b}] (2t);
\draw[line width=0.8, dashed] (2b) to[bend left=-{\b}] (3b);
\draw[line width=0.8, dashed] (1l) to[bend left={\b}] (3t);
\begin{scope}[even odd rule, overlay]
\clip (-6,-6) rectangle (6,6)
(pA) -- (pB) -- (pC) -- (pD) -- cycle
(qA) -- (qB) -- (qC) -- (qD) -- cycle
(rA) -- (rB) -- (rC) -- (rD) -- cycle;
\draw[line width=0.8] (1r) to[bend left=-{\b}] (2t);
\draw[line width=0.8] (2b) to[bend left=-{\b}] (3b);
\draw[line width=0.8] (1l) to[bend left={\b}] (3t);
\end{scope}
\draw[fill=white, line width=0.8] (0,3) ellipse ({\r} and \s);
\draw[fill=blue!5, line width=0.8, rotate=120] (0,3) ellipse ({\r} and \s);
\draw[fill=white, line width=0.8, rotate=-120] (0,3) ellipse ({\r} and \s);
\foreach \angle in {0,120,-120} {
\begin{scope}[rotate=\angle]
\draw[decoration = {zigzag, segment length=1.4mm, amplitude=0.3mm}, decorate, line width=0.8] (-1.3,3) -- (-2.3,3);
\draw[decoration = {zigzag, segment length=1.4mm, amplitude=0.3mm}, decorate, line width=0.8] (1.3,3) -- (2.3,3);
\filldraw (-1.3,3) circle (0.06);
\filldraw ( 1.3,3) circle (0.06);
\end{scope}}
\draw[line width=0.8] (q1) to[out=15, in=240] (m12);
\draw[line width=0.8, dashed] (q2) to[out=40, in=190] (m12);
\draw[line width=0.8] (q1) to[out=275, in=70] (m23);
\draw[line width=0.8, dashed] (q2) to[out=270, in=110] (m23);
\draw[line width=0.8] (q1) to[out=135, in=345] (m31) node[shift={(-0.27, 0.17)}, black] {\Large$\ell$};
\draw[line width=0.8, dashed] (q2) to[out=160, in=310] (m31);
\filldraw[red!90!black] (q2) circle (0.06);
\filldraw[red!90!black] (q1) circle (0.06);
\draw[blue!65, line width=1, midarrow=0.55] ({-0.62*\r},1.65) node[shift={(1.50, -0.15)}, black] {\Large$U_{\theta_1'}$} arc[start angle=180, end angle=360, x radius={0.62*\r}, y radius={0.62*\s}];
\draw[dashed, blue!65, line width=1] ({0.62*\r},1.65) arc[start angle=0, end angle=180, x radius={0.62*\r}, y radius={0.62*\s}];
\draw[blue!65, line width=1, midarrow=0.55, rotate=-120] ({-0.62*\r},1.65) arc[start angle=180, end angle=360, x radius={0.62*\r}, y radius={0.62*\s}] node[shift={(-0.43, -0.30)}, black] {\Large$U_{\theta_2'}$};
\draw[blue!65, line width=1, dashed, rotate=-120] ({0.62*\r},1.65) arc[start angle=0, end angle=180, x radius={0.62*\r}, y radius={0.62*\s}];
\end{tikzpicture}}}
\hspace{\stretch{2}}
\begin{tikzpicture}[scale=0.8, baseline={(0,-1.8)}]
	\draw[line width=0.6] (-2,-1.5) -- (-2,1.5) -- (2,1.5) -- (2,-1.5) -- cycle;
	\draw[fill, blue!8] (0,0) circle (0.8);
	\draw[line width=0.8] (0,0) circle (0.8);
	\draw[line width=0.8, decoration={zigzag, segment length=1.4mm, amplitude=0.3mm}, decorate] (-2,0) -- (-1,0);
	\draw[line width=0.8, decoration={zigzag, segment length=1.4mm, amplitude=0.3mm}, decorate] (1,0) -- (2,0);
	\draw[line width=0.8, decoration={zigzag, segment length=1.4mm, amplitude=0.3mm}, decorate] (-0.5,0) -- (0.5,0);
	\fill (-1,0) circle (1.4pt) node[shift={(-0.05, -0.25)}] {\small $b_\ell$};
	\fill (1,0) circle (1.4pt) node[shift={(0.10, -0.25)}] {\small $b_r$};
	\fill[red!90!black] (-0.5,0) circle (1.4pt) node[black, shift={(0.10, 0.25)}] {\small $a_\ell$};
	\fill[red!90!black] (0.5,0) circle (1.4pt) node[black, shift={(-0.07, 0.25)}] {\small $a_r$};
\end{tikzpicture}
\hspace{\stretch{1}}
\caption{Left: A $\bZ_n$-symmetric pinwheel $\cM_n$, glued to $n$ copies of the reservoir, for $n=3$. The topological lines can be deformed into cycles $U_{{\theta'}_{\!\!j}}$ but cannot be removed by continuous deformation. The red dots are $\bZ_n$ fixed points, connected by geodesics of length $\ell$, and the $\bZ_n$ quotient is shaded.
Right: The quotient $\cM_n/\bZ_n$ of the pinwheel is a disk with two marked points, $a_\ell$ and $a_r$. The quotient $M_n/\bZ_n$ of the total replicated manifold is a plane with two additional marked points, $b_\ell$ and $b_r$.}
\label{fig: pinwheel}
\end{figure}

At the other extreme, the boundary conditions can be filled by a fully connected pinwheel geometry $\cM_n$, as in Fig.~\ref{fig: pinwheel}-left, with topological weight $e^{2(1-n)S_0}$. Now the topological lines can no longer be removed by deformation: the wormhole acts as a topological obstruction. So symmetrisation can affect the traces, but in order to quantify the effect we should find the on-shell geometry.

The pinwheel geometry admits a $\bZ_n$ isometry with two fixed points (Fig.~\ref{fig: pinwheel}-left), has a single modulus given by the geodesic length $\ell$ between them, and carries a Schwarzian mode $\varphi(\tau)$ at its asymptotic boundary. The quotient by $\bZ_n$ is a unit disk $|w| \leq 1$ with two conical singularities at $a_\ell$ and $a_r$, coming from the fixed points (Fig.~\ref{fig: pinwheel}-right). As detailed in \cite{Hollowood:2024uuf}, writing the metric as $\dd s^2 = e^{2\lambda} |\dd w|^2$, integrating out the dilaton in the gravitational region forces the conformal factor $\lambda(w, \bar w)$ to satisfy Liouville's equation with source terms encoding a $2\pi/n$ opening angle at each singularity, and subject to asymptotic AdS boundary conditions. Parametrising the boundary by $w(\tau) = e^{i \varphi( \tau )}$, $\lambda$ is determined by $\varphi(\tau)$ and $\ell$, and one can write the JT action in terms of them.

The path integral $\int\! \dd\vec\theta\, \cZ_\theta[M_n]$ can be evaluated using a saddle-point approximation. This gives two equations: one for $\varphi(\tau)$ and one for the modulus $\ell$. The EOM for $\varphi$ has a source given by the integral over the angles $\theta_j$ of correlation functions of the matter theory with the insertion of topological lines $U_{\theta_j}$:
\begin{multline}
\label{Schwarz eom}
\frac{\phi_r}{2\pi} \frac{\dd}{\dd \tau} \Bigl[ \bigl\{ w, \tau \bigr\} + 2 \, \bigl( \partial_w^2\lambda - (\partial_w \lambda)^2 \bigr) \, w'(\tau)^2 \Bigr] = {} \\
{} = i \, \frac{\int\! \dd \vec \theta \; \bigl\langle T_{yy}(i \tau) \, U_{\theta_1} \dots U_{\theta_n} \bigr\rangle_{M_n} }{ \int\! \dd \vec \theta \; \bigl\langle U_{\theta_1}\dots U_{\theta_n} \bigr\rangle_{M_n}} + \text{c.c.} \,.
\end{multline}
Here $T$ is the matter stress tensor, and $M_n$ is the total geometry obtained by gluing the pinwheel $\cM_n$ to the $n$-sheeted exterior geometry.
Individual correlation functions are not $\bZ_n$ invariant. However, their integral in $\dd \vec \theta$ is, making it consistent to seek $\bZ_n$-invariant solutions. We can then work with correlation functions on $M_n / \bZ_n$ in the presence of twist operators. For that, we need the complex structure of $M_n / \bZ_n$, obtained by gluing the exterior disk $|e^{2\pi y/\beta}| >1$ and the interior disk $|w|<1$. The gluing is described by biholomorphic maps $F,G$ satisfying $F(e^{2\pi i \tau/\beta}) = G\bigl( e^{i \varphi(\tau)}\bigr)$, which solve the conformal welding problem \cite{Almheiri:2019qdq, Sharon:2006}. One can finally map the sources to the flat $z$-plane:
\be
\label{Schwarz eom 2}
\eqref{Schwarz eom} = \frac{i}{n} \, \Bigl( \frac{\dd F}{\dd y} \Bigr)^{\!2} \, \llangle T_{zz} \rrangle_\bC - \frac{i c}{24\pi} \bigl\{ F, y \bigr\} + \text{c.c.}
\ee
where we used the shorthand notation
\be
\llangle T_{zz} \rrangle_\bC \equiv \frac{\int\! \dd \vec \theta \, \bigl\langle T_{zz}(z) \, \sigma_n^\theta(z_1) \, \bar\sigma_n^\theta(z_2) \, \sigma_n(z_3) \, \bar\sigma_n(z_4) \bigr\rangle_\bC }{ \int\! \dd \vec \theta \, \bigl\langle \sigma_n^\theta(z_1) \, \bar\sigma_n^\theta(z_2) \, \sigma_n(z_3) \, \bar\sigma_n(z_4) \bigr\rangle_\bC}
\ee
and the insertion points are $z = F(e^{2\pi i \tau/\beta})$, $z_1 = F(b_r)$, $z_2 = F(b_\ell)$, $z_3 = G(a_\ell)$, $z_4 = G(a_r)$.

The Schwarzian equation \eqref{Schwarz eom 2} is difficult to solve because the maps $F,G$ depend on $\varphi$ through the welding condition. However, near $n=1$ the welding is nearly trivial: $\varphi(\tau) \simeq 2\pi\tau/\beta$, $F(e^{2\pi y/\beta}) \simeq e^{2\pi y/\beta}$, $G(w) \simeq w$. Therefore, the welding problem and Schwarzian equation can be linearised around $n=1$ \cite{Almheiri:2019qdq}.

When expanding $\delta\varphi(\tau)$ in Fourier modes $e^{2\pi im\tau/\beta}$, only the three modes $m \in \{0,\pm1\}$ determine the on-shell action at order $(n-1)$. On the other hand, by the conformal Ward identities, the source $\llangle T_{zz} \rrangle_\bC$ near $n=1$ can be expressed in terms of the von Neumann entropy of the matter state reduced to two intervals $\sR = [b_r, b_\ell]$ and $\sI = [a_\ell, a_r]$, symmetrised on $\sR$. We denote this entropy as $S_\text{mat}[\sR_\text{sym} \cup \sI]$, where $\sR_\text{sym}$ indicates that we have symmetrised over $\sR$. As we show in detail in \cite{BMTTV-toappear}, the three equations for $\varphi(\tau)$ and the one for $\ell$ are equivalent to
\be
\label{extremisation S_gen}
\partial_{a_i} S_\text{gen}[\sR_\text{sym} \cup \sI] = \partial_{\bar a_i} S_\text{gen}[\sR_\text{sym} \cup \sI] = 0
\ee
for $i=\ell, r$, therefore determining the points $a_\ell$, $a_r$. Here $S_\text{gen}$ denotes the generalised entropy \cite{Faulkner:2013ana}:
\be
\label{eq:S_gen-island}
S_\text{gen}[\sR_\text{sym} \cup \sI] = \frac{\text{Area}(\partial \smsp \sI)}{4G_\text{N}} + S_\text{mat}[\sR_\text{sym} \cup \sI] \,,
\ee
where $\text{Area}/4G_\text{N} \equiv (S_0 + \Phi)$ in JT gravity. In \cite{BMTTV-toappear} we also show that, on-shell and near $n=1$, $\Tr(\rho_\sS^n)$ is equal to the exponential of $(1-n) S_\text{gen}$ up to higher orders in $(n-1)$. Therefore, using \eqref{extremisation S_gen}, the semiclassical contribution to $S(\rho_\sS)$ is the generalised entropy $S_\text{gen}[\sR_\text{sym} \cup \sI]$ evaluated at its extremum.
When multiple extrema exist, $S(\rho_\sS)$ is determined by the one with the smallest generalised entropy.
In fact, our result can be regarded as an extension of the Lewkowycz--Maldacena argument \cite{Lewkowycz:2013nqa} to symmetrised states $\rho_\sS$.
$\sI$ is the island \cite{Almheiri:2019hni}, and $\partial \smsp \sI$ is the quantum extremal surface (QES) \cite{Engelhardt:2014gca}. Without the topological operators, one reproduces the prescription that extremisation of $S_\text{gen}[\sR \cup \sI]$ computes $S(\rho)$ \cite{Engelhardt:2014gca}, without symmetrisation.

The entanglement asymmetry of the radiation is thus determined by the following extremisation problem:
\be
\label{asym min min}
\Delta S(\rho) = \min_\sI \ext_{\partial \smsp \sI} S_\text{gen}[\sR_\text{sym} \cup \sI] - \min_\sI \ext_{\partial \smsp \sI} S_\text{gen}[\sR \cup \sI] \,. \;\,
\ee
Note that each generalised entropy is extremised independently, so the islands that determine the ordinary and the symmetrised entropy need not coincide.

It is convenient to express the symmetrised matter entropy in terms of the matter asymmetry $\Delta S_\text{mat}$, defined by symmetrising only on $\sR$
\footnote{The Hartle--Hawking state of matter is symmetric, therefore the reduced density matrix on $\sR \cup \sI$ has vanishing asymmetry with respect to the joint symmetrisation of both regions. Here, instead, we symmetrise with respect to $\sR$ only.}:
\be
\label{sym mat entropy from asymmetry}
S_\text{mat}[ \sR_\text{sym} \cup \sI ] = S_\text{mat}[ \sR \cup \sI ] + \Delta S_\text{mat}[ \sR \cup \sI] \,.
\ee
The matter asymmetry is not universal---it is not fixed by conformal symmetry alone---but it becomes universal in special limits. The R\'enyi asymmetries can be computed using twist operators:
\be
\label{sn 2}
\Delta S_n = \frac{1}{1{-}n} \log \int\! \dd\vec\theta \; \frac{ \langle \sigma_n^\theta(0) \, \bar\sigma_n^\theta(\eta) \, \sigma_n(1) \, \bar\sigma_n(\infty) \rangle }{ \langle \sigma_n(0) \, \bar\sigma_n(\eta) \, \sigma_n(1) \, \bar\sigma_n(\infty) \rangle} \,,
\ee
where $\eta \equiv (b_r - b_\ell)(a_\ell - a_r) / (b_r - a_\ell)(b_\ell - a_r)$ is the cross ratio. In the limit $\eta \to 1$, the OPE expansion gives
\be
\bar\sigma_n^\theta(\eta) \, \sigma_n(1) \,\simeq\, C_\theta \, |1- \eta|^{\Delta_\theta-2\Delta_n} \, \sigma^\theta(1) \,,
\ee
where $C_\theta$ is an OPE coefficient and $C_0=1$. The lightest operator $\sigma^\theta$ appearing in the OPE corresponds, under the state/operator map, to the ground state in the twisted Hilbert space $\cH_{\theta_1}\otimes\dots\otimes\cH_{\theta_n}$.
The factor $|1-\eta|^{\Delta_\theta}$ localises the integral near the minimum of $\Delta_\theta$. For unitary theories with a unique normalisable vacuum, a discrete operator spectrum, and a faithful $\U(1)$ action, this minimum is at $\theta_j = 0$ mod $2\pi$ $\forall\,j$, and, using spectral flow \cite{Schwimmer:1986mf, Benjamin:2020swg}, near this point
\be
\label{delta theta}
\Delta_\theta = k \, \bigl( \theta_1^2 + \ldots + \theta_n^2 \bigr) / (2\pi)^2 \,,
\ee
where $k$ is the level of the $\U(1)$ current algebra
\footnote{More generally, when an 't~Hooft anomaly is present, $k$ is the average of the left and right levels.}.
Hence, for $\eta \approx 1$ and taking $n \to 1$, the saddle-point approximation gives
\footnote{The same leading double-logarithmic behaviour appears in the mutual-information difference between a free chiral fermion and its $\U(1)$-invariant subtheory \cite{Arias:2018tmw}.}
\be
\label{matter asymmetry}
\Delta S_\text{mat} \simeq \frac{1}{2} \log\biggl[ - \frac{ek}{2\pi} \log|1-\eta|^2 \biggr] \,.
\ee

We can finally compute the asymmetry of the radiation from \eqref{asym min min}. The second term, the radiation entropy, was already computed in \cite{Almheiri:2019yqk}. At early times,
the no-island saddle dominates,
so $S_\text{gen}[\sR] = S_\text{mat}[\sR]$, where 
\be
\label{eq:smat}
S_\text{mat}[\sR] = \frac{c}{3} \log \biggl[ \frac{\beta}{\pi \varepsilon} \cosh \biggl( \frac{2\pi t}{\beta} \biggr) \biggr]
\ee
is the matter entropy in the Hartle--Hawking state reduced to $\sR$, and $\varepsilon$ is an ultraviolet cutoff
\footnote{We absorbed the parameter $\epsilon$, entering the boundary conditions for JT gravity, into the ultraviolet cutoff $\varepsilon$.}.
This follows from the covariant single-interval entanglement entropy in the CFT vacuum, $S = \frac c6 \log \bigl( \frac{ |w_\ell - w_r| \raisebox{-0.1em}[0em][0em]{\scriptsize${}^2$} }{ \Omega_\ell \, \Omega_r \, \varepsilon^2 } \bigr)$ \cite{Calabrese:2004eu} continued to Lorentzian time, where $\Omega$ is the conformal factor. For $t \gg \beta$, the matter entropy grows linearly in $t$.

At late times, the dominant contribution comes from an island $\sI$ whose endpoints approach $\sR$, in the sense that the cross ratio $\eta\to1$ \cite{Almheiri:2019yqk}. In this limit, $S_\text{mat}[\sR \cup \sI]$ reduces to the sum of two single-interval entropies. By left-right symmetry, we impose $a_\ell^\pm = a_r^\mp$ and $b_\ell^\pm = b_r^\mp$. Then it suffices to work with the right endpoints, with the two sides contributing equally:
\begin{align}
\label{eq:sgen late times}
S_\text{gen}[\sR \cup \sI] &= 2 \biggl[ S_0 + \frac{2\pi\phi_r}{\beta} \, \frac{1-a_r^+a_r^-}{1+a_r^+a_r^-} + {} \\
&\qquad {} + \frac{c}{6} \log \biggl( -\frac{(a_r^+-b_r^+)(a_r^--b_r^-)}{\Omega_a \, \Omega_b \, \varepsilon^2} \biggr) \biggr], \nn
\end{align}
from \eqref{eq:S_gen-island}. Here $b_r^\pm=\pm e^{\pm 2\pi t/\beta}$, $\Omega_a=(1+a_r^+a_r^-)/2$, and $\Omega_b=2\pi/\beta$. For $\phi_r/\beta \gg c$, extremisation with respect to $a^\pm_r$ gives a QES just outside the horizons, with coordinates
\be
\label{ordinary QES}
a_r^\pm = a_\ell^\mp \,\simeq\, \pm e^{\pm 2\pi (t \mp t_\text{scr})/\beta} \,.
\ee
Here $t_\text{scr} = (\beta / 2\pi) \log \bigl( 12 (S_\text{BH} - S_0)/c \bigr)$ is the scrambling time \cite{Sekino:2008he, *Shenker:2013pqa}, while $S_\text{BH} = S_0 + 2\pi \phi_r / \beta$ is the BH entropy of each horizon. The extremised generalised entropy is
\be
S_\text{gen}[\sR \cup \sI]_\text{ext} \,\simeq\, 2 S_\text{BH} + \tfrac c3 \log \bigl( \tfrac\beta{\pi \varepsilon} \bigr) \,,
\ee
where the second term is the effect of the ultraviolet cutoff. The QES satisfies the assumption $\eta \approx 1$ for times larger than the scrambling time. The transition in the entropy happens at the Page time
\be
t_\text{Page} \,\simeq\, \frac{ 3\beta S_\text{BH} }{ \pi c } \,.
\ee

Consider now the symmetrised radiation entropy. At early times,
again the no-island saddle dominates,
so $S_\text{gen}[\sR_\text{sym}] = S_\text{mat}[\sR_\text{sym}]$. But since the Hartle--Hawking state is symmetric, symmetrising $\sR$ leaves the state unchanged and thus $S_\text{mat}[\sR_\text{sym}] = S_\text{mat}[\sR]$ as in \eqref{eq:smat}.

At late times, we seek an island $\sI$ in the regime $\eta \to 1$. The symmetrised generalised entropy acquires an extra contribution from the matter asymmetry, see \eqref{sym mat entropy from asymmetry}: $S_\text{gen}[ \sR_\text{sym} \cup \sI] = S_\text{gen}[ \sR \cup \sI] + \Delta S_\text{mat}[ \sR \cup \sI]$ in terms of \eqref{eq:sgen late times} and \eqref{matter asymmetry} (continued to Lorentzian time). Extremising with respect to $a^\pm_r$ yields the small variations
\begin{align}
\Delta a_r^+ = \Delta a_\ell^- &\,\simeq\, - e^{2\pi(t- t_\text{scr})/\beta} \; \frac{ 3\beta }{ 4\pi c \, t } \,, \\
\Delta a_r^- = \Delta a_\ell^+ &\,\simeq\, e^{-2\pi t/\beta} \; \frac{3\beta}{8\pi c \, t } \,, \nn
\end{align}
relative to \eqref{ordinary QES}.
Compared with the QES for $\sR$, the QES for $\sR_\text{sym}$ is displaced inwards along a spacelike direction. Our assumption about the cross ratio is justified since $\eta \simeq 1 - e^{- 4\pi (t - t_\text{scr}/2)/\beta}$. The generalised entropy is
\be
\label{eq:sgen sym final}
S_\text{gen}[ \sR_\text{sym} \cup \sI]_\text{ext} \,\simeq\, 2 S_\text{BH} + \tfrac{c}{3} \log \bigl( \tfrac{\beta}{\pi \varepsilon} \bigr) + \frac12 \log \biggl( \frac{4 ek \, t}\beta \biggr) \,.
\ee
Equating this expression with the early-time entropy \eqref{eq:smat} determines the delayed Page time for the symmetrised state
\be
t_\text{sym} \,\simeq\, t_\text{Page} + \frac{3\beta}{4\pi c} \log \biggl( \frac{ 12 e k \, S_\text{BH} }{ \pi c} \biggr) \,.
\ee
Combining these results with the island prescription \eqref{asym min min}, we obtain the radiation entanglement asymmetry in three distinct regimes:
\be
\label{radiation asymmetry curve}
\Delta S(\rho) = \begin{cases}
0 & \text{for } t < t_\text{Page} \,, \\
\frac{2\pi c}{3\beta} \, t - 2S_\text{BH} & \text{for } t_\text{Page} < t < t_\text{sym} \,, \\
\frac12 \log \bigl( \frac{4ek}\beta \, t \bigr) & \text{for } t_\text{sym} < t \,.
\end{cases}
\ee
This curve is depicted in Fig.~\ref{fig: curve}. The asymmetry exhibits two transitions, corresponding to changes in the dominant QES, first for $S(\rho)$ and later for $S(\rho_\sS)$.

\medskip

\paragraph{Gravitational corrections.}
Before the Page time, the asymmetry vanishes up to nonperturbative corrections, because the identity between disk contributions in \eqref{eq:disk moments} is valid off-shell. At late times, instead, perturbative gravitational corrections can potentially be comparable to the increase in entropy due to symmetrisation.

While the replica-symmetric saddles admit a continuation in $n$, generic fluctuations around them break replica symmetry. Therefore, the contributions from fluctuations must be evaluated at integer $n$ and then continued near $n=1$. At late times and fixed integer $n$, symmetrisation changes the matter effective action and shifts the pinwheel saddle. These effects, however, are suppressed by $1/c$, suggesting that the one-loop corrections to the unsymmetrised and symmetrised pinwheel saddles are equal to leading order. Further details will be discussed in \cite{BMTTV-toappear}. Thus, although perturbative gravitational corrections can be important for the individual entropies, we expect them to cancel in the late-time asymmetry up to $1/c$ corrections.

Near the transitions, other saddles that break replica symmetry can become important. For instance, in the canonical-ensemble model of \cite{Penington:2019kki}, contributions to the path integral that break replica symmetry smooth the Page transition over a window spanning $O\bigl( G_\text{N}^{-1/2} \bigr)$ radiation qubits. By contrast, in Page's model the transition is
sharper, extending over only $O(1)$ qubits. Whether similar effects arise in our model remains an open question. Since the two transitions are separated by a time interval that grows only logarithmically with $S_\text{BH}$, the smoothing may obscure the intermediate regime.

\medskip

\paragraph{Discussion.}
Entanglement asymmetry provides a quantitative probe of symmetry breaking whose universal late-time behaviour applies to a broad class of matter CFTs, complementing earlier studies of global-symmetry violation by replica wormholes \cite{Chen:2020ojn, Hsin:2020mfa}.

The late-time logarithmic growth $\Delta S \simeq \frac12 \log t$ can be understood heuristically from charge fluctuations. As the number $N \sim t$ of emitted charged degrees of freedom increases, the charge distribution broadens as \mbox{$\Delta Q \sim \sqrt N$}. When coherences between charge sectors are sufficiently strong, removing them produces an entropy increase $\Delta S \sim \log \Delta Q \sim \frac12 \log t$ (see also \cite{Milekhin:2021lmq, Gotta:2026tum}). Note that the leading logarithmic coefficient is independent of the central charge $c$. While the radiation entropy saturates at the Page time, the entanglement asymmetry continues to grow logarithmically, revealing symmetry-breaking information invisible to the ordinary entropy.

JT gravity captures the low-energy near-horizon dynamics of near-extremal higher-dimensional black holes. Our results therefore suggest analogous behaviour in four dimensions, although a direct calculation remains desirable.

Our asymmetry curve \eqref{radiation asymmetry curve} agrees with the behaviour found in the Page model \cite{Ares:2023ggj} at early and late times (provided that one keeps the number of black-hole qubits fixed while increasing that of radiation qubits). However, gravitational corrections may wash out the intermediate regime in our model, leaving no clearly distinguishable interval over which the linear approximation holds. 

In the Page model, the global state is asymmetric from the outset; in random quantum circuits, asymmetry instead develops dynamically from a symmetric initial state \cite{Ares:2023ggj, *Russotto:2024pqg, Ares:2025ljj}. Although the two models exhibit similar radiation asymmetry, their black-hole asymmetries differ markedly. Computing the latter in gravity could distinguish these scenarios.

We also find that the domain of dependence of the island associated with the symmetrised state $\rho_\sS$ lies inside that of the original state $\rho$, see Fig.~\ref{fig: regions}. Since symmetrisation is a conditional expectation \cite{Casini:2019kex, Benini:2025lav}, this nesting suggests a geometric manifestation of the loss of accessible information under conditional expectations (see also \cite{Faulkner:2020hzi, *Leutheusser:2022bgi, *AliAhmad:2024saq} for other examples).


\medskip

\begin{acknowledgments}
\textit{Acknowledgments}. We thank Filiberto Ares, Nicolò Bragagnolo, Pasquale Calabrese, Andrea Legramandi, Angelo Russotto, and Zhenbin Yang for useful discussions.
This work was supported by the ERC-COG grant NP-QFT No. 864583,
the MUR-FARE2020 grant No. R20E8NR3HX,
and the MUR-PRIN2022 grant No. 2022NY2MXY.
We are also supported by the INFN ``Iniziativa Specifica"  GAST and  ST\&FI.
\end{acknowledgments}

\nocite{BTV-toappear}
\nocite{Benini:2025hbj}
\nocite{Arias:2018tmw}
\bibliography{AsymmetryReplicaWormholes_PRL.bib}

\end{document}